# ROUTING-AWARE EARLY FLOORPLANNING VIA GNN-SEEDED SIMULATED ANNEALING

*Shao-Yu Wei, Hung-Ying Chu*, Tzu-Wei Huang, Chi-Huang Chiang*
*Wang-Dauh Tseng, Yu-Cheng Lin, and Rung-Bin Lin*

Department of Computer Science and Engineering, Yuan Ze University, Taoyuan, Taiwan
{s1123332, s1111521, s1113315, s1111528}@mail.yzu.edu.tw
{wdtseng, linyu, csrlin}@saturn.yzu.edu.tw

## ABSTRACT

As SoC designs become increasingly interconnect-dominated, early floorplanning must consider global-routing feasibility before complete RTL, netlist, and detailed routing information is available. A compact floorplan though has a smaller chip area, it may not be routable due to shrinking global-routing resources. This work hence proposes a GNN-seeded simulated annealing (SA) framework to obtain an optimized non-compact floorplan. When compared with pure SA, the proposed framework reduces the average global routing proxy score by 13.08%. When wire length minimization is emphasized, it achieves up to 20.23% improvement.

## 1. INTRODUCTION

As modern System-on-Chip (SoC) designs continue to grow in number of IPs and interconnect complexity, early floorplanning has become an important step for enabling physical implementation feasibility [1], [2]. At this stage, designers usually rely on estimated IP block areas, shape constraints, interface requirements, and inter-block connectivity to make early layout decisions. Since these decisions directly affect chip area, routing-channel availability, feedthrough usage, and global-routing feasibility, early floorplanning should not only reduce chip area but also reserve sufficient routing resources for subsequent global routing.

Unlike area-driven compact floorplanning, global-routing-aware early floorplanning is a multi-objective optimization problem. A highly compact floorplan has a smaller chip area, but it owns fewer resources for completing routing. Conversely, reserving excessive routing space may improve routability but also increase chip cost. In addition, soft blocks can support feedthrough connections with extra area overhead whereas hard macros and edge blocks behave as global-routing obstacles. These characteristics require a floorplanner to simultaneously minimize chip area, wire length, channel capacity, feedthrough usage, etc.

Traditional optimization methods, such as simulated annealing (SA) and force-directed (FD) placement, have been widely used for floorplanning and placement because of their strong search capability [4], [5]. However, when channel generation, global-routing demand, overflow estimation, and feedthrough cost are considered, their computational cost can increase rapidly with chip size and routing resource demand [6]. Learning-based methods, including graph neural networks (GNNs), can efficiently generate placement solutions from data [7], [8], but a standalone neural model may not efficiently handle solution legality, channel construction, routing congestion, and overflow repair. This motivates a hybrid strategy that uses learning-based initialization to provide a good initial solution for SA while still retaining SA’s capability for local refinement and global optimization.

To address the aforementioned challenge, this work develops a global-routing-aware GNN-seeded SA framework for early floorplanning. A learned initializer, trained with optimized floorplan data from Problem C of ICCAD 2026 CAD Contest [9], is employed to provide a good initial floorplanning solution for SA. The SA then refines the solution to obtain a routable floorplan before global routing. Finally, a so-generated floorplan is evaluated using a global-routing-aware proxy flow which carries out channel generation, global-routing path generation, overflow repair, and proxy-score evaluation. When compared with pure SA, using eight benchmark cases derived from those of Problem D of IC/CAD Contest 2024 [16] and an example of Problem E of IC/CAD Contest 2026 [3], the proposed framework reduces the average global routing proxy score by 13.08%. When wire length minimization is emphasized, it achieves up to 20.23% improvement.

## 2. PROBLEM DESCRIPTION

This work targets Problem E of IC/CAD Contest 2026 [3], *Early Floorplanning with Global Route*. The input to this problem includes a netlist, design information, and technology data. A netlist describes a set of interconnected rectangular blocks for a design. The design information specifies the floorplan outline and block data. A legal floorplan must place all blocks inside the chip outline without overlap. A block can be either a hard block, soft block, or edge block. A hard block has a fixed width and height and is treated as a routing obstacle. A soft block has a changeable width and height under an aspect-ratio range and a fixed area. However, it allows feedthrough wires at the expense of additional area. An edge block has a fixed width and height, should be located at the designated chip boundary, and is also treated as a routing obstacle. For example, a net connecting an edge block to a soft block cannot pass through an intervening hard block and must detour through available routing channels, while it may pass through a feedthrough-enabled soft block with additional area overhead. Therefore, an overly compact floorplan may reduce chip area but also shrink routing channels, increase feedthrough overhead, and cause channel overflow. Hence, our goal is to generate a minimal-area yet routable floorplan.

For global routing, each rectilinear region which is not occupied by the blocks in a floorplan is decomposed into routing channels. For simplicity, channels are formed by drawing a vertical line at each corner of the rectilinear region. One can refer to [3] for the details. During global routing, signals can route through channels or feedthroughs in soft blocks. In contrast, hard macros and edge blocks are treated as global-routing obstacles and cannot be used for feedthrough. Since channel capacity is limited by wire density and feedthrough usage may introduce additional area cost, this problem requires balancing chip area, wire length, channel utilization, and feedthrough cost. According to Problem E [3], a floorplanning solution will be penalized by channel overflow, feedthrough overflow, illegal feedthrough usage, failed global-routing paths, and block overlap. Since the full official evaluator for Problem E had not been released at the time of this writing, a floorplan is evaluated using our customized global-routing-aware proxy evaluator which employs a proxy score designed based on Problem E’s goal and its global-routing penalty terms. The proxy score is defined as

$$S_{proxy}(\lambda) = \frac{A_{outline}}{10^6} + \lambda \frac{WL_{weighted}}{10^6} + 10\, W_{overflow} + \frac{A_{FT-overflow}}{10^6} \quad (1)$$

Here, $A_{outline}$ is the area calculated based on floorplan outline, $WL_{weighted}$ is the estimated wire length, $W_{overflow}$ is the total channel overflow width, $A_{FT-overflow}$ is the feedthrough area overflow. A lower score indicates a better routing-aware result. Typically, $\lambda = 1$ is used. To study wire length sensitivity, $\lambda = 10$ is used while keeping all other penalty terms unchanged.

# 3. METHODOLOGY

This section presents the proposed GNN-seeded SA framework for routing-aware early floorplanning. The framework contains four stages: initial floorplan generation, SA refinement, routing-aware representation construction, and proxy-score evaluation. The goal is to use GNN as a learned initializer whereas SA and the routing-aware post-processing flow further improve and evaluate the final solution, respectively.

## 3.1 Overview

The proposed framework is designed to combine the fast inference capability of learning-based methods with the local search capability of traditional optimization methods. Instead of using GNN as a standalone solver, this work uses a GNN-generated floorplan as the initial solution for SA. The SA stage then refines the floorplan under a fixed pre-global-routing floorplan-generation budget. Doing so allows the learned prior to guide the search process while maintaining the flexibility of SA-based optimization [4], [12].

As shown in Fig. 1, in Stage 1 of the proposed framework, an initial floorplan is generated based on block features and inter-block connectivity. This stage can be implemented using either GNN-Grid or GNN-FD. GNN-Grid predicts relative block ordering along the x- and y-directions, whereas GNN-FD predicts connectivity-aware spatial tendencies based on FD supervision. In Stage 2, SA refines the initial floorplan through local modifications, including block movement, block swapping, and soft-block shape adjustment. The time budget is applied only to this pre-global-routing floorplan-generation stage, so pure SA and GNN-FD+SA can be compared under the same generation runtime limit. In Stage 3, the refined floorplan is converted into a global-routing-aware representation. Global-routing paths are generated through available channels or feedthrough-enabled soft blocks. In Stage 4, the final result is evaluated using our customized global-routing-aware proxy score. All the methods studied in this work will use the same global-routing-aware proxy flow for showing the effectiveness of the initializer and the time-budgeted SA refinement.

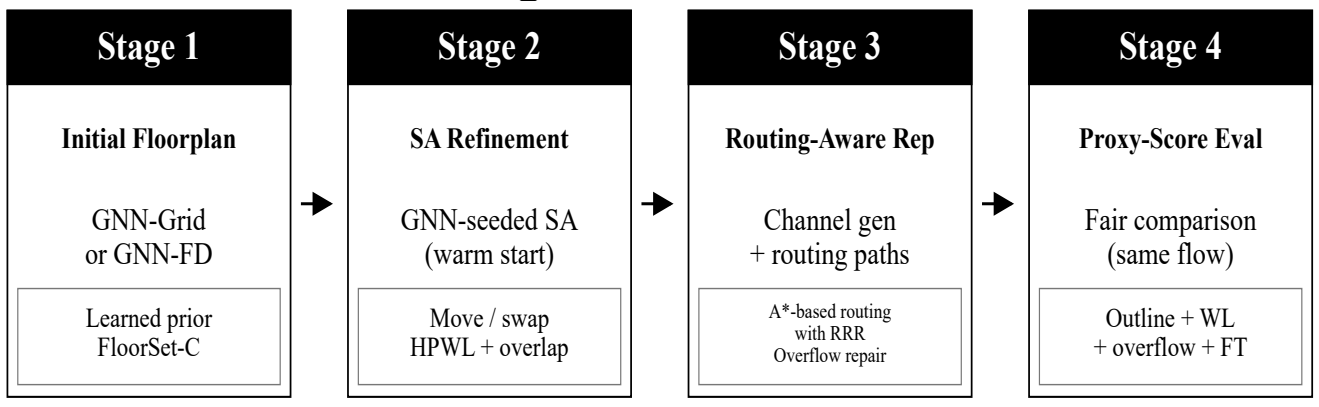

Fig. 1. The proposed GNN-seeded floorplanning framework.

## 3.2 GNN-based floorplan initializer

The first stage of the proposed framework generates an initial floorplan using a GNN-based initializer. Each block is represented as a node, and each inter-block connection is represented as a weighted edge. The node features include block area, block type, shape information, outline-related features, boundary constraints, and connectivity degree. The edge weights are extracted from the connection matrix. This graph representation allows the GNN-based initializer to learn spatial relationships among blocks from both geometric and connectivity information [10], [11].

This work evaluates two GNN-based initializers: GNN-Grid and GNN-FD. GNN-Grid learns relative block ordering along the x- and y-directions. Instead of directly predicting absolute coordinates, GNN-Grid predicts ordering scores, which are then decoded into a legal floorplan through grid-based legalization. Doing so avoids unstable coordinate regression and provides a structured initial floorplan.

GNN-FD uses FD (Force-Directed) layout labels as supervision [5]. The FD labels provide connectivity-aware spatial tendencies, encouraging highly connected blocks to be placed closer in the generated floorplan. GNN-FD adopts an MPNN-based architecture [11] and is trained using optimized *FloorSet* data from Problem C [9]. During inference, GNN-FD directly predicts normalized spatial tendencies and soft-block shape information, which are then decoded into legal block locations and dimensions.

After decoding, edge blocks are assigned to their designated boundary regions, hard macros must keep their fixed dimensions, and soft blocks are adjusted according to their area and aspect-ratio constraints. Although both GNN-Grid and GNN-FD can be used as floorplan initializers, the hybrid flow finally selects GNN-FD as the warm starter for SA because its FD-supervised labels provide good connectivity-aware spatial guidance for subsequent local refinement. The effectiveness of this choice is further examined in Section 4.

## 3.3 Time-budgeted SA refinement

After an initial floorplan is generated by a GNN-seeded floorplan initializer, SA as a refinement engine [4] is employed to optimize the initial floorplan. In contrast to pure SA whose search starts from a rule-based initial floorplan, the proposed hybrid flow starts the search from a GNN-FD-generated floorplan. This follows the idea of combining learning-guided initialization with stochastic local search, where the learned prior provides a better starting region and SA further explores local alternatives [12].

During refinement, SA modifies non-fixed blocks through local operations, including block movement, block swapping, and soft-block shape adjustment. Edge blocks remain constrained to their designated boundary regions, and hard macros must keep their fixed dimensions. The SA objective considers estimated wire length, block overlap penalty, and outline overflow penalty, which are common factors in floorplanning optimization [13]. SA accepts a candidate solution according to the annealing temperature and its objective value, allowing the search to escape poor local optimal solutions in the early stage and gradually converge toward a global optimal solution as the temperature decreases.

In this work, the time budget is applied only to the pre-global-routing floorplan-generation stage. For pure SA, the budget includes rule-based initialization and SA refinement. For GNN-FD+SA, the budget includes GNN inference, decoding, legalization, and SA refinement. Global-routing time is not included in this budget. This setting ensures that pure SA and GNN-FD+SA are compared under the same floorplan-generation runtime limit, so the benefit of the GNN-FD warm start can be evaluated fairly.

## 3.4 Routing-aware representation and proxy evaluation

After SA refinement, the resulting floorplan is converted into a global-routing-aware representation. All methods studied in this work are evaluated using our global-routing-aware proxy flow. Our global router generates global-routing paths which may go through available routing channels and feedthrough-enabled soft blocks. It adopts A*-based path search algorithm with a rip-up-and-reroute (**RRR**) procedure [14], [15]. If channel overflow or failed global-routing paths remain after initial path generation, the same overflow-aware repair and rerouting procedure is applied to all the methods. Therefore, GNN-Grid, GNN-FD, pure SA, and GNN-FD+SA differ only in floorplan generation and refinement, not in our downstream global-routing algorithm.

Finally, all generated global-routing results are evaluated using our customized global-routing-aware proxy score, as defined in (1). Since every method uses the same global-routing-aware proxy flow, the comparison will mainly show the quality of the floorplan initializers and the effectiveness of time-budgeted SA refinement.

# 4. EXPERIMENTAL RESULTS

## 4.1 Experimental setup

This work evaluates the proposed methods using eight Problem-E-style early-floorplanning benchmark cases, denoted as case0 to case7. In this work, a Problem-E-style benchmark case refers to a benchmark represented using the main input/output specification of Problem E. The cases from case0 to case6 are derived from the benchmarks of Problem D of IC/CAD Contest 2024 [16] whereas

case7 is an official Problem E example test case. Since Problem D focuses on chip-level global routing, including channel area, routing congestion, detours, and wire length, these derived cases are suitable for global-routing-aware early-floorplanning evaluation. During derivation, connection JSON files, block configuration JSON files, and DEF files are processed to extract chip outlines, block dimensions, connectivity, and feedthrough-related block types. Table I shows the number of blocks and number of nets in each benchmark. The experiments are performed on an Apple M4 Pro platform with 24 GB unified memory. In our evaluation, the proxy score is computed with $\lambda = 1$ whereas $\lambda = 10$ is used for the wire length emphasized analysis.

TABLE I. BENCHMARK STATISTICS OF THE E-STYLE CASES

| **Case** | **C0** | **C1** | **C2** | **C3** | **C4** | **C5** | **C6** | **C7** |
| --- | --- | --- | --- | --- | --- | --- | --- | --- |
| **Number of Blocks** | 47 | 47 | 175 | 175 | 76 | 76 | 191 | 7 |
| **Number of Nets** | 160 | 116 | 704 | 485 | 194 | 146 | 675 | 11 |

## 4.2 Initializer comparison

Table II shows the proxy scores of the floorplans generated by the four initializers — GNN-Grid, GNN-FD, FD, and SA-30sec, and their runtime. Here, SA-30sec denotes the pure SA baseline in which SA is executed for 30 seconds to generate a floorplan, and the generated floorplan is then evaluated through the same routing-aware post-processing flow. GNN-Grid achieves a slightly lower average proxy score than GNN-FD, 331.64 versus 332.88, but the difference is only 0.37%, indicating that the two GNN-based initializers achieve comparable solution quality. Nevertheless, GNN-FD uses 61.24% less total runtime, 38.02s versus 98.10s, and also uses 60.79% less routing time, 34.44s versus 87.83. Therefore, GNN-FD is selected as the learned initializer for the hybrid flow because it takes much less time to produce competitive routing-friendly initial floorplan.

TABLE II. INITIALIZER COMPARISON BEFORE SA REFINEMENT

| Method | Avg. $S_{proxy}$ | Total Time (sec) | Route Time (sec) |
| --- | --- | --- | --- |
| **GNN-FD** | **332.88** | **38.02** | **34.44** |
| GNN-Grid | 331.64 | 98.10 | 87.83 |
| FD | 338.01 | 425.05 | 414.07 |
| SA-30sec | 284.33 | 288.66 | 257.32 |

## 4.3 Time-budgeted comparison

Table III compares pure SA and the proposed GNN-FD+SA framework under different pre-global-routing floorplan-generation runtime budgets. The table reports the average scores over the eight benchmark cases, and the improvement is computed as

$$(S_{SA} - S_{GNN-FD+SA})/S_{SA} \tag{2}$$

Under all evaluated budgets, GNN-FD+SA achieves a lower average $S_{proxy}$ than pure SA. Using SA-600sec as the main baseline, GNN-FD+SA-600sec reduces the average $S_{proxy}$ from 233.89 to 203.28, corresponding to a 13.08% improvement. In addition, GNN-FD+SA benefits from the larger refinement budget, improving from 213.33 at 300sec to 203.28 at 600sec. In contrast, pure SA does not show strictly monotonic improvement with a larger budget, suggesting that its internal SA objective does not always align perfectly with the final global-routing-aware proxy score.

Table IV further reports the case-wise comparison between SA-600sec and GNN-FD+SA-600sec. Although GNN-FD+SA-600sec is slightly worse than SA-600sec on case00, it achieves lower proxy scores on the other seven benchmark cases. In particular, larger improvements are observed on case03 and case05, where the proxy score is reduced from 510.49 to 410.01 and from 138.27 to 87.58, respectively. These results indicate that a GNN-FD warm start helps guide SA toward a more favorable search region.

TABLE III. TIME-BUDGETED COMPARISON UNDER $\lambda = 1$

| Time Budget | SA Avg. $S_{proxy}$ | GNN-FD+SA Avg. $S_{proxy}$ | Average improvement |
| --- | --- | --- | --- |
| 30sec | 284.33 | 249.43 | 12.27% |
| 60sec | 260.30 | 240.49 | 7.61% |
| 300sec | 231.65 | 213.33 | 7.91% |
| **600sec** | **233.89** | **203.28** | **13.08%** |

Figure 2 shows the convergence curves of SA-600sec and GNN-FD+SA-600sec on case06. GNN-FD+SA-600sec reaches a lower best-so-far cost during the search process, indicating that the learned initializer improves the search efficiency of SA under the same pre-global-routing floorplan-generation runtime budget.

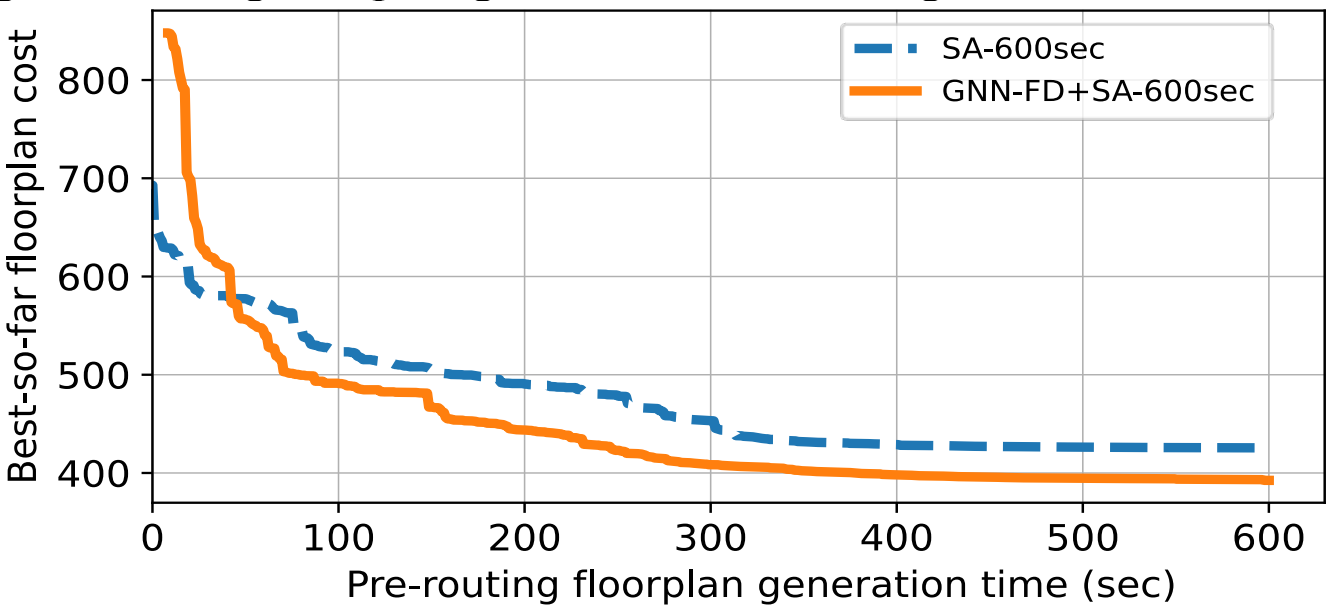

Fig. 2. Convergence curves of SA-600sec and GNN-FD+SA-600sec on case06.

## 4.4 Wire length oriented optimization

To further examine whether the proposed framework remains effective when wire length is emphasized, our proxy score is evaluated with $\lambda = 10$, while all other penalty terms remain unchanged. Table V shows that GNN-FD+SA consistently achieves a lower average $S_{proxy}$ than pure SA under all evaluated pre-global-routing floorplan-generation runtime budgets. Under the 600-sec budget, the proposed framework reduces the average $S_{proxy}$ from 1512.45 to 1206.41, i.e., a 20.23% improvement. Compared with the 13.08% improvement under $\lambda = 1$, the proposed framework achieves a larger improvement of 20.23% when wire length is emphasized. This result indicates that the GNN-FD initializer is particularly effective when our proxy score places a stronger emphasis on wire length minimization.

TABLE V. WIRE LENGTH-EMPHASIZED COMPARISON UNDER $\lambda = 10$

| Time Budget | SA Avg. $S_{proxy}$ | GNN-FD+SA Avg. $S_{proxy}$ | Improvement |
| --- | --- | --- | --- |
| 30sec | 2016.83 | 1667.62 | 17.31% |
| 60sec | 1776.62 | 1578.29 | 11.16% |
| 300sec | 1490.02 | 1306.83 | 12.29% |
| **600sec** | **1512.45** | **1206.41** | **20.23%** |

TABLE IV. CASE-WISE COMPARISON UNDER 600SEC AND $\lambda = 1$

| **Method** | **C0** | **C1** | **C2** | **C3** | **C4** | **C5** | **C6** | **C7** | **Average** |
| --- | --- | --- | --- | --- | --- | --- | --- | --- | --- |
| **SA-600sec** | 56.18 | 55.72 | 451.27 | 510.49 | 108.49 | 138.27 | 537.75 | 12.92 | 233.89 |
| **GNN-FD+SA-600sec** | 58.00 | 54.19 | 407.05 | 410.01 | 96.88 | 87.58 | 499.69 | 12.86 | 203.28 |
| **Improvement** | -3.24% | 2.75% | 9.80% | 19.68% | 10.70% | 36.66% | 7.08% | 0.46% | 13.08% |

Figure 3 shows our generated global-routing result for case06 using the proposed GNN-FD+SA flow. The figure illustrates the resulting floorplan, vertical routing channels, and global-routing paths after our global-routing-aware proxy flow, providing a qualitative example of the proposed framework on a large benchmark case.

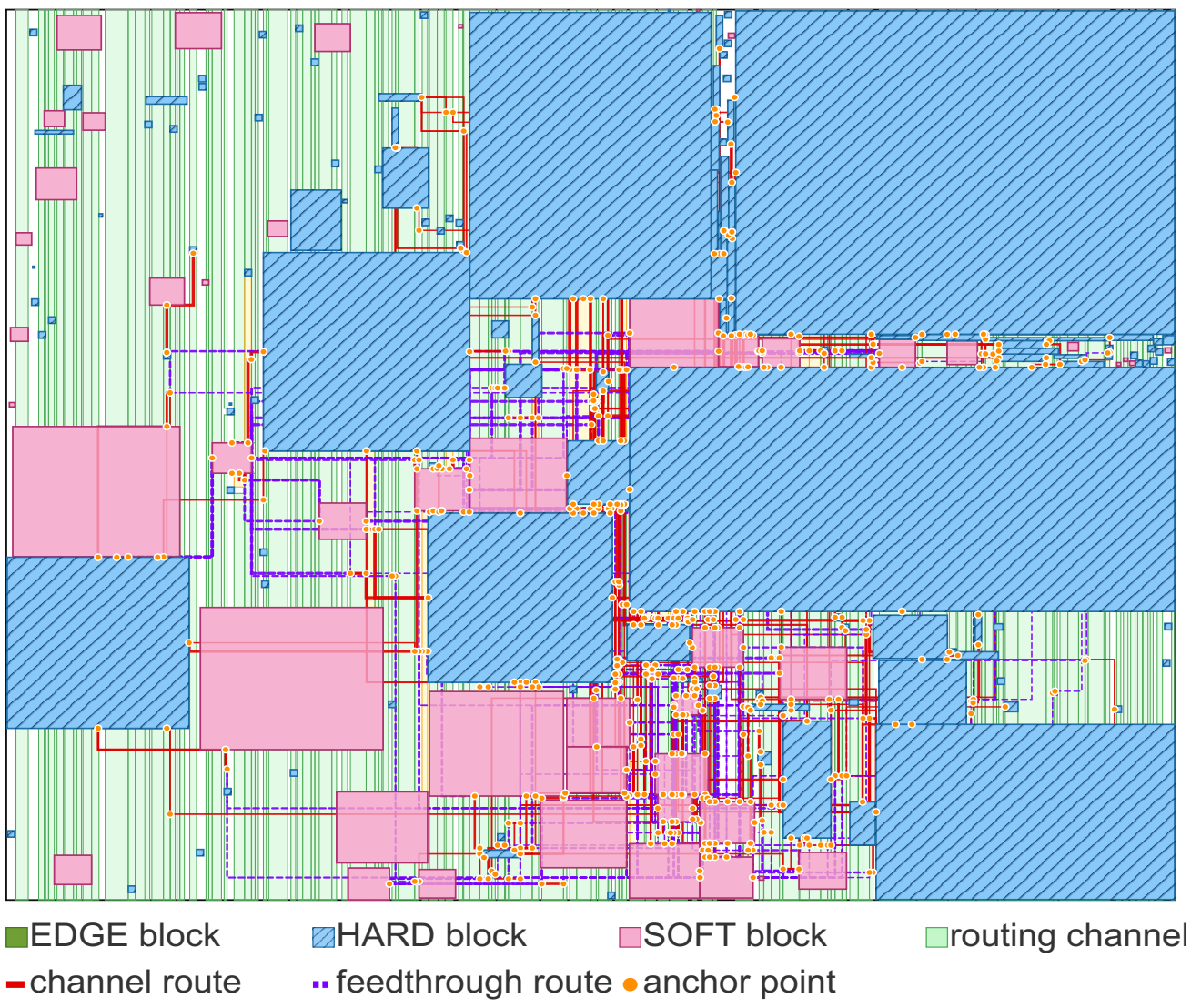

Fig. 3. Final routing result of case06 generated by GNN-FD+SA-600sec.

Table VI reports additional results on two selected MCNC hard-block benchmarks, AMI33 and AMI49[17]. Since these benchmarks do not include Problem-E-style feedthrough-enabled soft-blocks and edge-block constraints, the proxy score in (1) consists of only the first three terms and hence their results are reported separately. The proposed GNN-FD+SA framework achieves a slightly better score on AMI33. However, it obtains a slightly worse score on AMI49. One possible reason is that the GNN prior trained on FloorSet data from Problem C [9] may introduce a domain bias that does not transfer well to hard-block-only benchmarks without feedthrough-enabled soft blocks. These results suggest that the proposed framework can be extended to classical MCNC hard-block benchmarks, but its main advantage is more evident in Problem-E-style global-routing-aware cases.

TABLE VI. RESULTS ON TWO MCNC HARD-BLOCK BENCHMARKS

| Score setting | Method | AMI33 | AMI49 |
| --- | --- | --- | --- |
| $\lambda=1$ | SA-600sec | 6.84 | 62.25 |
| $\lambda=1$ | GNN-FD+SA-600sec | 6.80 | 62.44 |
| $\lambda=10$ | SA-600sec | 41.29 | 81.16 |
| $\lambda=10$ | GNN-FD+SA-600sec | 40.92 | 83.03 |

## 5. CONCLUSION

This work proposes a GNN-seeded SA framework for global-routing-aware early floorplanning. Instead of using GNN as a standalone solver to directly generate the final solution, the proposed framework uses GNN-FD as a learned initializer to provide connectivity-aware spatial guidance for directing SA toward a better initial search region. Experimental results show that GNN-FD+SA achieves better solution quality than pure SA under the same pre-global-routing floorplan-generation runtime budget. GNN-FD+SA with a runtime of 600s reduces the average proxy score from 233.89 to 203.28, achieving a 13.08% improvement. When the proxy score emphasizes wire length minimization, the proposed framework achieves an improvement of up to 20.23%.